\documentclass[11pt,a4paper]{article}
\usepackage[T1]{fontenc}
\usepackage[utf8]{inputenc}
\usepackage{lmodern,microtype}
\usepackage[margin=27mm]{geometry}
\usepackage{amsmath,amssymb,amsthm,mathtools,booktabs,array}
\usepackage[dvipsnames]{xcolor}
\usepackage{soul}
\usepackage{hyperref}
\hypersetup{colorlinks=true,linkcolor=MidnightBlue,citecolor=MidnightBlue,urlcolor=MidnightBlue,
pdftitle={Quantum entropies violate classical entropy inequalities without entanglement},pdfauthor={Marco Fanizza}}
\DeclareMathOperator{\Tr}{Tr}
\DeclareMathOperator{\diag}{diag}

\newcommand{\Z}{\mathcal Z}
\newcommand{\ket}[1]{|#1\rangle}
\newcommand{\bra}[1]{\langle#1|}

\newtheorem{theorem}{Theorem}[section]
\newtheorem{proposition}[theorem]{Proposition}

\theoremstyle{definition}
\theoremstyle{remark}\newtheorem{remark}[theorem]{Remark}
\numberwithin{equation}{section}
\allowdisplaybreaks[2]
\title{Quantum entropies violate classical entropy inequalities\\without entanglement}
\author{Marco Fanizza\\
  \small Inria, Télécom Paris--LTCI, Institut Polytechnique de Paris, Palaiseau, France}
\date{}
\begin{document}
\maketitle
\begin{abstract}
We show that there exist fully separable states whose entropy vectors cannot be approximated arbitrarily well by classical entropy vectors.
We prove the separation by exhibiting a fully separable state that violates a balanced classical entropy inequality, disproving the conjecture of Cadney, Linden and Winter.
One approach to proving the separation uses the relation between quantum conditioning and polymatroid duality: we show, by purification, that a classical violation of the formal dual of a balanced inequality gives a violation of the corresponding quantum-conditioned inequality, and that local Fourier measurements produce a fully separable realization with independent uniform classical registers.
The violations of polymatroid duality of Kaced and Wu, Liu and Kang imply separations of the classical and fully separable entropy cones on six and five parties, respectively.
We go further by exhibiting a family of states, consisting of mixtures of six product states on four classical bits and one qubit, violating the unconstrained Zhang--Yeung inequality conditioned on the qubit system.
Such mixtures can be arbitrarily close in trace distance to a fully classical state, proving the existence of a classical entropy inequality whose violation can occur with even the faintest amount of quantumness without entanglement.
\end{abstract}

\noindent\textit{AI statement.} Large language models were used to find the results and to draft the text.
The author revised and reorganized the material and takes responsibility for the correctness of its content.

% Source: sections/result.tex
\section{Introduction and main result}

Entropy inequalities constrain the correlations that can occur among the subsystems of a multipartite state.
In this work, we show that these constraints can distinguish fully separable quantum states from classical probability distributions.
We obtain this separation using the unconstrained Zhang--Yeung inequality conditioned on a common quantum memory.

%A fully classical state is diagonal in a local product basis.
%A fully separable state is a convex combination of product states, whose local factors need not be jointly diagonalizable.
%Our five-qubit construction uses four classical registers and one qubit memory.
%Thus noncommuting states in a single register suffice to violate an entropy inequality that holds for every classical distribution.

Let $S(R)=-\Tr\rho_R\ln\rho_R$ denote the von Neumann entropy of a marginal, and let
\[
 I(A:B\mid C)=S(AC)+S(BC)-S(C)-S(ABC)
\]
denote conditional mutual information.
For four classical variables, we write the Zhang--Yeung inequality~\cite{ZY1998} in the form given by Dougherty, Freiling and Zeger~\cite[Theorem~3]{DFZ2011} as $\Z\ge0$, where
\begin{equation}\label{eq:ordinary}
\begin{split}
 \Z={}&2I(A:B\mid C)+I(A:C\mid B)+I(B:C\mid A)\\
      &+I(A:B\mid D)+I(C:D)-I(A:B).
\end{split}
\end{equation}
We consider the corresponding quantity conditioned throughout on a further register $Q$:
\begin{equation}\label{eq:conditioned}
\begin{split}
 \Z_Q={}&2I(A:B\mid CQ)+I(A:C\mid BQ)+I(B:C\mid AQ)\\
      &+I(A:B\mid DQ)+I(C:D\mid Q)-I(A:B\mid Q).
\end{split}
\end{equation}
For five classical registers, $\Z_Q\ge0$ follows by applying Zhang--Yeung to each conditional distribution given $Q=q$ and averaging over $q$.
Our main result shows that a quantum memory changes this conclusion, even for fully separable states.

\begin{theorem}\label{thm:main}
There are fully separable states of five qubits $A,B,C,D,Q$ for which $\Z_Q<0$.
The first four registers can be classical.
In particular, a six-product-state family satisfies
\begin{equation}\label{eq:main-asymptotic}
 \Z_Q(\rho_\varepsilon)
 =\frac1{21}\varepsilon^2\ln\varepsilon^2+O(\varepsilon^2)<0
\end{equation}
for all sufficiently small nonzero $\varepsilon$.
As $\varepsilon\to0$, $\rho_\varepsilon$ converges in trace distance to a fully classical state $\rho_0$.
\end{theorem}

Section~\ref{sec:analytic} derives the asymptotic formula~\eqref{eq:main-asymptotic} for the six-state family.
A negative value of~\eqref{eq:conditioned} rules out every classical distribution with the same marginal entropies.
The inequality therefore witnesses quantumness without entanglement.

For the calculations below, write $X_I$ for the registers indexed by $I\subseteq\{A,B,C,D\}$.
Expanding~\eqref{eq:ordinary} in entropies gives the coefficients
\begin{equation}\label{eq:coefficients}
\begin{array}{c|rrrrrrrrrrr}
I&A&B&C&AB&AC&BC&AD&BD&CD&ABC&ABD\\\hline
c_I&-2&-2&-1&3&3&3&1&1&-1&-4&-1.
\end{array}
\end{equation}
They obey $\sum_I c_I=0$ and $\sum_{I\ni i}c_I=0$ for each register $i$.
Thus, with $h_Q(I)=S(X_I\mid Q)=S(X_IQ)-S(Q)$,
\begin{equation}\label{eq:conditional-functional}
 \Z_Q=\sum_I c_Ih_Q(I)=\sum_I c_IS(X_IQ).
\end{equation}
In particular, the classical five-party inequality $\Z_Q\ge0$ is balanced in every party, including $Q$. In fact, balanced inequalities remain balanced after conditioning, in both the classical and quantum cases: in $\sum_I c_I[S(X_IQ)-S(Q)]$, each original register retains its coefficient sum, while each summand contributes $c_I-c_I=0$ to the coefficient sum for $Q$.
Theorem~\ref{thm:main} therefore gives a fully separable counterexample to the conjecture of Cadney, Linden and Winter that every balanced classical entropy inequality holds for von Neumann entropy~\cite[Sec.~VI]{Cadney2012}.

\paragraph{A duality approach.}
A single classical distribution violating the formal dual of a balanced classical entropy inequality suffices to disprove the conjecture.
The construction below turns such a distribution into a fully separable counterexample.
Let $Q$ purify a state $\sigma$ on $n$ registers $A_1,\ldots,A_n$.
Write $N=\{1,\ldots,n\}$ and $h(J)=S(A_J)_\sigma$, with $h(\varnothing)=0$.
In the pure state $\ket\Psi_{A_NQ}$, the complement of $A_JQ$ is $A_{N\setminus J}$, and the complement of $Q$ is $A_N$.
Hence
\begin{equation}\label{eq:purification}
 S(A_J\mid Q)_\Psi=S(A_JQ)_\Psi-S(Q)_\Psi
                   =h(N\setminus J)-h(N).
\end{equation}
The same difference occurs in the polymatroid duality formula applied to $h$~\cite{Kaced2018},
\begin{equation}\label{eq:dual-profile}
 h^\perp(J)=h(N\setminus J)-h(N)+\sum_{i\in J}h(\{i\}).
\end{equation}
For a linear functional $L(h)=\sum_J c_Jh(J)$, its formal dual is $L^\perp(h)=L(h^\perp)$.
If $L$ is balanced, each singleton entropy $h(\{i\})$ enters $L(h^\perp)$ with coefficient $\sum_{J\ni i}c_J=0$.
Combining~\eqref{eq:purification} and~\eqref{eq:dual-profile} gives
\begin{equation}\label{eq:purification-dual}
 \sum_J c_J S(A_J\mid Q)_\Psi
 =\sum_J c_J h(N\setminus J)-\Bigl(\sum_J c_J\Bigr)h(N)=L^\perp(h).
\end{equation}
For Zhang--Yeung, $\sum_J c_J=0$ as well, so the joint entropy $h(N)$ also drops out.

Suppose now that $h$ is the entropy vector of a classical law $p$ and that $L^\perp(h)<0$.
Its canonical purification
\begin{equation}\label{eq:canonical-purification}
 \ket{\Psi_p}_{A_NQ}=\sum_{y:\,p(y)>0}\sqrt{p(y)}\ket y_{A_N}\ket y_Q
\end{equation}
then violates $L$ conditioned on $Q$ by~\eqref{eq:purification-dual}.
Measuring each $A_i$ in a Fourier basis leaves a pure state on $Q$ for each tuple of outcomes.
Recording the outcomes in separate classical registers $X_i$ therefore gives a mixture of product states.
Section~\ref{sec:duality} shows that the outcomes are independent and uniform and that $S(X_J\mid Q)=S(A_J\mid Q)_{\Psi_p}+\sum_{i\in J}\ln d_i$, where $d_i$ is the dimension of $A_i$.
Balance cancels the terms $\ln d_i$, so the measured state has the same violation.

In fact, violations of the duals of balanced inequalities have already appeared in the literature.
Makarychev, Makarychev, Romashchenko and Vereshchagin (MMRV) proved a five-variable generalization of Zhang--Yeung inequality~\cite[Theorem~1, $n=2$]{MMRV2002}, and Kaced's distribution on five classical bits violates the formal dual of the MMRV inequality~\cite{Kaced2018}. Furthermore, Wu, Liu and Kang constructed a four-variable distribution violating the formal dual of Zhang--Yeung itself~\eqref{eq:ordinary}.
For the entropy vector $h$ of their ten-atom law at $\varepsilon=1/500$, they found $\Z^\perp(h)\simeq-0.000415$ bits~\cite[Theorem~1, Table~I and Eqs.~(2), (5)]{WuLiuKang2023}.
The four variables in their table take $3,2,2,3$ distinct values, respectively, and the ten atoms label an orthonormal basis of $Q$.
Fourier measurement thus gives a fully separable five-party state with $\Z_Q=\Z^\perp(h)<0$.
The classical and fully separable entropy cones therefore differ already on five parties.
% Source: sections/cones.tex
\section{Classical and quantum entropy cones}
\label{sec:cones}

Entropy cones are determined by homogeneous linear inequalities. In this section we review what is known about quantum entropy cones, and state the consequences of our results. The collection $\mathbf h(\rho)=\{S(A_I)\}_{\varnothing\ne I\subseteq[n]}$ is the entropy vector of an $n$-party state $\rho$.
Let $\mathcal E_n$ be the region of such vectors over arbitrary finite local dimensions.
Its closure $\mathcal Q_n=\overline{\mathcal E_n}$ is a convex cone~\cite{Pippenger2003}.
Via the same argument the closure of entropy vectors of separable states is a cone, since tensor products and classically flagged mixtures preserve full separability.
We write $\mathcal C_n$ and $\mathcal S_n$ for the classical and fully separable entropy cone, i.e.
 the closures of the regions obtained from finite classical distributions and fully separable states of arbitrary finite local dimensions, respectively.
Classical distributions can be realized as diagonal density matrices, and hence
\[
 \mathcal C_n\subseteq\mathcal S_n\subseteq\mathcal Q_n.
\]

For classical entropy, monotonicity and strong subadditivity generate the Shannon inequalities.
Equivalently, these are the inequalities generated by nonnegative conditional entropy and conditional mutual information.
Write $\Gamma_n$ for the cone defined by the Shannon inequalities.
For $n\le3$, $\mathcal C_n=\Gamma_n$.
For $n=4$, the Zhang--Yeung inequality gives $\mathcal C_4\subsetneq\Gamma_4$~\cite{ZY1998}.
Von Neumann entropy satisfies strong subadditivity, $I(A:B\mid C)\ge0$, and satisfies weak monotonicity, $S(A\mid B)+S(A\mid C)\ge0$ for disjoint $A,B,C$, but individual conditional entropies can be negative, as for an entangled pure pair.
Let $\mathcal V_n$ be the closed cone defined by the basic quantum inequalities, including nonnegativity.
Pippenger proved that $\mathcal Q_n=\mathcal V_n$ for $n\le3$~\cite{Pippenger2003}.
Whether $\mathcal Q_n\subsetneq\mathcal V_n$ for $n\ge4$ remains open~\cite{Huang2025}.

In the concluding discussion of~\cite{Cadney2012}, Cadney, Linden and Winter raised the possibility that every balanced inequality valid for Shannon entropy also holds for von Neumann entropy.
Our five-party inequality is both balanced and classically valid, and Theorem~\ref{thm:main} shows that this proposed extension fails even without entanglement:

\begin{theorem}[Separation of the five-party entropy cones]\label{thm:cone-separation}
The classical and fully separable entropy cones satisfy $\mathcal C_5\subsetneq\mathcal S_5$.
A fully separable state $\rho$ of four classical bits and one qubit realizes a vector $\mathbf h(\rho)\in\mathcal S_5\setminus\mathcal C_5$.
\end{theorem}
\begin{proof}
Every classical entropy vector satisfies $\Z_Q\ge0$, and this linear inequality extends by continuity to $\mathcal C_5$.
The state in Theorem~\ref{thm:main} satisfies $\Z_Q(\rho)<0$, so $\mathbf h(\rho)$ lies outside $\mathcal C_5$.
Since every classical distribution is realized by a fully separable diagonal state, $\mathcal C_5\subseteq\mathcal S_5$, and the inclusion is strict.
\end{proof}

A precedent for the separation of classical and quantum entropies via conditioning on a quantum system is the work by Beigi and Gohari~\mbox{\cite[Thm.~3(b)]{BeigiGohari2014}}, who exhibited a quantum extension of a classical joint distribution whose three conditional entropies cannot be simultaneosly reproduced by a classical extension. The separation in Theorem~\ref{thm:cone-separation}, with no restriction on having common classical marginal, requires a violation of a non-Shannon inequality.
Indeed, the conditional entropy $S(A\mid B)$ is nonnegative for a state separable across $A:B$.
\footnote{For a short argument, write $\rho_{AB}=\sum_k p_k\,\alpha_k\otimes\beta_k$.
Since each $\alpha_k\le I_A$, summing over $k$ gives $\rho_{AB}\le I_A\otimes\rho_B$.
Taking logarithms preserves the inequality, and tracing both sides against $\rho_{AB}$ gives $-S(AB)\le -S(B)$.
The same conclusion holds for singular states by continuity~\cite{VollbrechtWolf2002}.
Nielsen and Kempe prove the stronger statement that the spectrum of $\rho_{AB}$ is majorized by that of $\rho_B$ padded with zeros~\cite{NielsenKempe2001}.
Since strong subadditivity holds for all quantum states, fully separable states satisfy both families of Shannon inequalities.}
Whether the ordinary four-party inequality~\eqref{eq:ordinary} holds for every quantum state remains open. Nevertheless, some non-trivial classes of quantum states satisfy classical balanced inequalities.
For stabilizer states, Gross and Walter~\cite[Theorem~2 and Corollary~3]{GrossWalter2013} constructed a classical entropy model whose modular correction cancels by balance.
For bosonic Gaussian states, Rubboli et al.~\cite[Sec.~VII.C]{Rubboli2026} showed that the balanced linear inequalities for von Neumann entropies coincide with those for the differential entropies of classical Gaussian vectors and Chan~\cite[Theorem~2]{Chan2003} proved that every balanced linear inequality valid for discrete entropies also holds for differential entropies.
Fermionic Gaussian states also satisfy every balanced classical entropy inequality when the parties are groups of modes (Appendix~\ref{app:fermionic-gaussian}).

We also highlight that exact realizability must be distinguished from membership in the closure.
Linden and Winter proved an inequality under exact conditional-independence constraints~\cite{LindenWinter2005}, and Cadney, Linden and Winter obtained an infinite family of independent constrained inequalities~\cite{Cadney2012}.
As Linden and Winter observed, their theorem leaves open whether the entropy vectors it excludes can be approached by quantum states whose three conditional mutual informations tend to zero~\cite[Sec.~6]{LindenWinter2005}. Christandl, Durhuus and Wolff~\cite{Christandl2023} proved that for $n\ge3$ the region $\mathcal E_n$ of exactly realizable quantum entropy vectors is neither closed nor a cone. In our case, while both cones in Theorem~\ref{thm:cone-separation} are closed, the separable entropy set does not need the closure per se for the separation: the theorem gives a single fully separable state on five qubits whose entropy vector lies at positive distance from $\mathcal C_5$.

We conclude the section with an outlook on the outstanding question on the relation between classical and separable entropy cones. For $n\le3$, the classical and fully separable entropy cones coincide because $\mathcal C_n\subseteq\mathcal S_n\subseteq\Gamma_n$ and $\Gamma_n=\mathcal C_n$.
At four parties the bounds differ, and it is open whether $\mathcal S_4$ equals either $\mathcal C_4$ or $\Gamma_4$.
The outstanding validity of Zhang--Yeung inequality~\eqref{eq:ordinary} addresses part of this gap.
A proof for fully separable states would give $\mathcal S_4\subsetneq\Gamma_4$, while a fully separable violation would give $\mathcal C_4\subsetneq\mathcal S_4$.
By Theorem~\ref{thm:cone-separation}, the classical and fully separable cones first differ at either four or five parties.

\begin{remark}[The four-party case]
A four-party separation by the duality approach would require a classical violation of a dual inequality on three variables, since the memory $Q$ supplies the fourth party.
On three variables $\mathcal C_3=\Gamma_3$, and is closed under polymatroid duality~\cite{Kaced2018}. Therefore, this approach cannot supply a separation.
\end{remark}

% Source: sections/analytic_example.tex
\section{A five-qubit counterexample with six product states}
\label{sec:analytic}

\begin{proof}[Proof of Theorem~\ref{thm:main}]

The mixture of six product states is
\begin{equation}\label{eq:six-branches}
\begin{array}{c|c|c}
 ABCD&p_x&\ket{\psi_x(\varepsilon)}_Q\\\hline
0100&2/7&\ket{q_1}\\
0010&1/7&\ket0\\
0110&1/7&\ket{q_{-2}}\\
1110&1/7&\ket{q_0}\\
1101&1/7&\ket{q_2}\\
0111&1/7&\ket{q_2}
\end{array}
\qquad
\rho_\varepsilon=\sum_xp_x\ket x\bra x\otimes
                    \ket{\psi_x(\varepsilon)}\bra{\psi_x(\varepsilon)}.
\end{equation}
The classical labels $x$ give orthogonal blocks, and the trace distance between $\ket{q_t}$ and $\ket1$ is $|\varepsilon t|/\sqrt{1+\varepsilon^2t^2}$.
Thus $\tfrac12\|\rho_\varepsilon-\rho_0\|_1\le|\varepsilon|\sum_{x:\,x_B=1}p_x|t_x|=\tfrac87|\varepsilon|$.

At $\varepsilon=0$, the memory $Q$ records $B$ exactly, so the four terms in~\eqref{eq:conditioned} with $B$ as an argument vanish.
For $B=0$ the string is fixed at $0010$, and for $B=1$ the weights in~\eqref{eq:six-branches} give
\[
 \Pr(A=0\mid B=1,C=c)=\Pr(D=0\mid B=1,C=c)=\tfrac23
 \qquad(c=0,1).
\]
Thus $A$ and $D$ are each independent of $C$ given $B$, and
\[
 \Z_Q(\rho_0)=I(A:C\mid B)+I(C:D\mid B)=0.
\]

We now keep these probabilities fixed and perturb only the memory states.
Since $\Z_Q(\rho_0)=0$, the entropy expansion~\eqref{eq:conditional-functional} gives
\[
 \Z_Q(\rho_\varepsilon)
 =\sum_{\varnothing\ne I\subseteq\{A,B,C,D\}}c_I
   \bigl[s_I(\varepsilon)-s_I(0)\bigr],
 \qquad s_I(\varepsilon)=S(X_IQ)_{\rho_\varepsilon}.
\]

The $B=0$ branch retains $\ket0$.
On each $B=1$ branch $x$, prepare $\ket{q_{t_x}}$, where
\[
 \ket{q_t}=\frac{\ket1+\varepsilon t\ket0}{\sqrt{1+\varepsilon^2t^2}},
 \qquad
 \left.\frac{d}{d\varepsilon}\langle0\mid q_t\rangle
 \right|_{\varepsilon=0}=t.
\]
Thus the \emph{slope} $t_x$ is the initial rate of change of the $\ket0$ amplitude on branch $x$.

For each $I$ in~\eqref{eq:coefficients}, a fixed outcome $X_I=z$ selects the strings $G=\{x:x_I=z\}$ from~\eqref{eq:six-branches}.
Writing $M^I_z$ for the corresponding block on $Q$ and $P_G$ for its weight, we have
\[
 \rho_{X_IQ}=\sum_z\ket z\bra z\otimes M^I_z,\qquad
 M^I_z=\sum_{x\in G}p_x\ket{\psi_x}\bra{\psi_x},\qquad
 P_G=\sum_{x\in G}p_x.
\]
Changing the sign of $\varepsilon$ conjugates each block by $\diag(-1,1)$, so its entropy is even in $\varepsilon$.
A block containing $0010$ gives no logarithmic term because it is constant if that string is alone, and otherwise has full rank at $\varepsilon=0$, so its entropy is analytic there and changes by $O(\varepsilon^2)$.

In each remaining nonempty block all strings have $B=1$, so $M^I_z(0)=P_G\ket1\bra1$ and the block has eigenvalues \(P_G\) and \(0\). We now compute the leading change in the smaller eigenvalue.
Let $\bar t_G$ be the mean slope in this block and $a_G$ its weight times the variance of the slopes,
\[
 \bar t_G=\frac{1}{P_G}\sum_{x\in G}p_xt_x,\qquad
 a_G=\sum_{x\in G}p_x(t_x-\bar t_G)^2.
\]
Expanding the determinant gives
\[
 \det M^I_z=\varepsilon^2\!\left[
 P_G\sum_{x\in G}p_xt_x^2-\Bigl(\sum_{x\in G}p_xt_x\Bigr)^2
 \right]+O(\varepsilon^4)
 =P_G a_G\varepsilon^2+O(\varepsilon^4).
\]
The eigenvalues sum to $P_G$ and their product is $O(\varepsilon^2)$, so the larger one is $P_G+O(\varepsilon^2)$.
Dividing the determinant by this eigenvalue gives $a_G\varepsilon^2+O(\varepsilon^4)$ for the smaller one.
With $L_\varepsilon=-\varepsilon^2\ln\varepsilon^2$, the smaller eigenvalue contributes $a_G L_\varepsilon+O(\varepsilon^2)$ to the block entropy, while the contribution from the larger eigenvalue changes by $O(\varepsilon^2)$.
Summing over the blocks of $X_I$ gives
\[
 s_I(\varepsilon)-s_I(0)=a_I L_\varepsilon+O(\varepsilon^2),\qquad
 a_I=\sum_{G:\,0010\notin G}a_G,
\]
where the sum runs over the nonempty blocks for this $I$.

For example, for $I=A$ only the $A=1$ block enters the sum, with slopes $0$ and $2$ of weight $1/7$ each, giving $a_A=((0-1)^2+(2-1)^2)/7=2/7$.
Applying the variance formula to the strings in~\eqref{eq:six-branches} gives
\[
\begin{array}{c|rrrrrrrrrrr}
 I&A&B&C&AB&AC&BC&AD&BD&CD&ABC&ABD\\\hline
 c_I&-2&-2&-1&3&3&3&1&1&-1&-4&-1\\
 21a_I&6&34&2&33&0&26&0&18&0&24&18
\end{array}
\]
Multiplying the two rows column by column and summing gives
\[
 21\sum_I c_Ia_I=-12-68-2+99+78+18-96-18=-1.
\]
Since $L_\varepsilon/\varepsilon^2\to+\infty$ as $\varepsilon\to0$, we obtain
\begin{equation}\label{eq:six-branch-asymptotic}
 \Z_Q(\rho_\varepsilon)=-\frac{L_\varepsilon}{21}+O(\varepsilon^2)
 =\frac{1}{21}\varepsilon^2\ln\varepsilon^2+O(\varepsilon^2)<0
\end{equation}
for all sufficiently small nonzero $\varepsilon$.
\end{proof}
% Source: sections/duality.tex
\section{A fully separable realization by Fourier measurement}
\label{sec:duality}

Let $Y_N=(Y_1,\ldots,Y_n)$ have joint law $p$, with $Y_i$ taking values in $\{0,\ldots,d_i-1\}$.
Write $h(J)=H(Y_J)$, $d_J=\prod_{i\in J}d_i$, and $J^c=N\setminus J$.
Measure each $A_i$ in the canonical purification~\eqref{eq:canonical-purification} in its Fourier basis and record the outcome in a separate classical register $X_i$.
The resulting state is
\begin{equation}\label{eq:fourier-state}
 \omega_{X_NQ}=\frac1{d_N}\sum_x\ket x\bra x\otimes
                  \ket{\phi_x}\bra{\phi_x},\qquad
 \ket{\phi_x}=\sum_y\sqrt{p(y)}
       e^{-2\pi\mathrm{i}\sum_i x_i y_i/d_i}\ket y_Q .
\end{equation}

\begin{proposition}[Conditional entropies of the Fourier outcomes]\label{prop:fourier-realization}
The state $\omega$ in~\eqref{eq:fourier-state} is fully separable across $X_1,\ldots,X_n,Q$, and the $X_i$ are independent and uniform.
For every $J\subseteq N$,
\begin{equation}\label{eq:fourier-profile}
 S(X_J\mid Q)_\omega=\ln d_J+h(J^c)-h(N).
\end{equation}
Consequently, for every balanced linear functional $L(f)=\sum_J c_J f(J)$,
\begin{equation}\label{eq:fourier-dual}
 \sum_J c_J S(X_J\mid Q)_\omega=L(h^\perp)=L^\perp(h).
\end{equation}
\end{proposition}

\begin{proof}
Each $\ket{\phi_x}$ has norm one, so each tuple $x$ has probability $1/d_N$.
This gives independent uniform outcomes, and~\eqref{eq:fourier-state} expresses $\omega$ as a mixture of product states.

Fix $J$ and split each tuple $y$ into $z=y_J$ and $w=y_{J^c}$.
The purification is
\[
 \ket{\Psi_p}=\sum_{z,w}\sqrt{p(z,w)}\,
       \ket z_{A_J}\ket w_{A_{J^c}}\ket{z,w}_Q .
\]
The label $z$ appears both in $A_J$ and in $Q$.
Tracing out $A_N$ leaves $Q$ diagonal with eigenvalues $p(z,w)$.
Averaging over the measurement outcomes preserves this marginal, so $S(Q)_\omega=H(Y_N)$.

To compute $S(X_JQ)_\omega$, fix the observed outcome $x_J$.
The unobserved outcomes $x_{J^c}$ are uniform, so the conditional state of $Q$ is
\[
\omega_{Q\mid x_J}
   =\frac{1}{d_{J^c}}\sum_{x_{J^c}}
       \ket{\phi_{(x_J,x_{J^c})}}\bra{\phi_{(x_J,x_{J^c})}} .
\]
Substituting the Fourier amplitudes from~\eqref{eq:fourier-state} gives
\[
 \begin{aligned}
 \langle z,w|\omega_{Q\mid x_J}|z',w'\rangle
   ={}&\sqrt{p(z,w)p(z',w')}\,
        e^{-2\pi\mathrm{i}\sum_{i\in J}x_i(z_i-z_i')/d_i}\\
     &\times\prod_{i\in J^c}
        \underbrace{\left(\frac{1}{d_i}\sum_{k=0}^{d_i-1}
            e^{-2\pi\mathrm{i}k(w_i-w_i')/d_i}\right)}_{\delta_{w_i,w_i'}} .
 \end{aligned}
\]
We can therefore write
\[
\omega_{Q\mid x_J}=\sum_w\ket{v_{x_J,w}}\bra{v_{x_J,w}},
 \qquad
 \ket{v_{x_J,w}}=\sum_z\sqrt{p(z,w)}\,
       e^{-2\pi\mathrm{i}\sum_{i\in J}x_i z_i/d_i}\ket{z,w}_Q .
\]
Vectors belonging to different $w$ have orthogonal supports.
Each $w$ with $p_{J^c}(w)>0$ thus contributes one rank-one block with eigenvalue $\lVert v_{x_J,w}\rVert^2=\sum_z p(z,w)=p_{J^c}(w)$.
Each $x_J$ has probability $1/d_J$, so the nonzero eigenvalues of the joint state on $X_JQ$ are $p_{J^c}(w)/d_J$, one for each pair $(x_J,w)$ with $p_{J^c}(w)>0$.
This gives $S(X_JQ)_\omega=\ln d_J+H(Y_{J^c})$.
Subtracting $S(Q)_\omega$ proves~\eqref{eq:fourier-profile}.
The same state $\omega$ gives this formula for every $J$.
By the definition of the polymatroid dual~\eqref{eq:dual-profile},
\[
 S(X_J\mid Q)_\omega-h^\perp(J)
     =\sum_{i\in J}\bigl(\ln d_i-h(\{i\})\bigr).
\]
After summing over $J$ with weights $c_J$, the coefficient of each $\ln d_i-h(\{i\})$ is $\sum_{J\ni i}c_J$, which vanishes by balance.
This proves~\eqref{eq:fourier-dual}.
\end{proof}

\begin{remark}
For each fixed $J$, the conditional entropy formula~\eqref{eq:fourier-profile} also follows from Lemma~2 of Renes and Boileau~\cite{RenesBoileau2008}.
In his OIST talk, Winter~\cite{WinterOIST2024} used random local Weyl shifts and phases to preserve balanced entropy expressions for an arbitrary quantum input.
For the purification above, the change of basis $\ket{y+a}_{A_N}\ket y_Q\mapsto\ket a_{A_N}\ket y_Q$ separates the Weyl shift $a$ from the phase state $\ket{\phi_x}_Q$.
Discarding the shift register and its classical record then gives precisely~\eqref{eq:fourier-state}.
\end{remark}

\section*{Acknowledgements}
I thank Matthias Christandl, Thomas C.~Fraser and Andreas Winter for very helpful comments.

\paragraph{Reproducibility.}
The accompanying code checks the six-branch variance table using exact arithmetic.
A Lean formalization also proves the existence of a fully separable five-qubit state with $\Z_Q<0$ for the family in Section~\ref{sec:analytic}, using density matrices, partial traces and von Neumann entropy.
The code and Lean formalization are available at \url{https://github.com/fanizzamarco/conditional-zhang-yeung}.

\paragraph{Note added.}
After making an earlier version of this manuscript \href{https://github.com/fanizzamarco/conditional-zhang-yeung/releases/tag/manuscript-2026-12-02}{publicly available on GitHub}, I learned of Hua Sun's independent construction of a five-party pure state violating the conditioned Zhang--Yeung inequality~\cite{Sun2026}.

\appendix
% Source: sections/fermionic_gaussian.tex
\section{Balanced entropy inequalities for fermionic Gaussian states}
\label{app:fermionic-gaussian}

Fermionic Gaussian states satisfy every balanced classical entropy inequality when the parties are groups of modes.
Let $\Gamma$ be the real Majorana covariance matrix and put $K=(I+\mathrm i\Gamma)/2$.
For a union $J$ of parties containing $m_J$ modes, the eigenvalues of the principal submatrix $K_J$ occur in pairs $x,1-x$ with $0\le x\le1$.
Each pair contributes the binary entropy $h_2(x)$ to $S(J)$~\cite{HacklBianchi2021}.
Writing $h_2$ as an integral and summing over pairs gives
\begin{align*}
 h_2(x)&=\int_0^\infty \ln\frac{(t+x)(t+1-x)}{t(t+1)}\,dt,\\
 S(J)&=\int_0^\infty
 \bigl[\ln\det(tI+K_J)-m_J\ln(t(t+1))\bigr]\,dt .
\end{align*}
For each $t>0$, let $Y_t$ be a circular complex Gaussian vector with covariance $tI+K$.
Its marginal on $J$ has differential entropy $h(Y_{t,J})=\ln\det(tI+K_J)+2m_J\ln(\pi e)$.
For a balanced classical inequality $\sum_J c_J H(X_J)\ge0$, we have $\sum_J c_Jm_J=0$.
Applying Chan's theorem~\cite[Theorem~2]{Chan2003} at each $t$ gives
\[
 \sum_J c_JS(J)=\int_0^\infty \sum_J c_J h(Y_{t,J})\,dt\ge0 .
\]

% Source: references.tex


\begin{thebibliography}{99}
\raggedright

\bibitem{ZY1998}
Z.~Zhang and R.~W.~Yeung, ``On characterization of entropy function via information inequalities,'' \emph{IEEE Trans. Inf. Theory} \textbf{44}, 1440--1452 (1998).
\href{https://doi.org/10.1109/18.681320}{doi:10.1109/18.681320}.

\bibitem{DFZ2011}
R.~Dougherty, C.~Freiling, and K.~Zeger, ``Non-Shannon Information Inequalities in Four Random Variables'' (2011).
\href{https://arxiv.org/abs/1104.3602}{arXiv:1104.3602}.

\bibitem{Cadney2012}
J.~Cadney, N.~Linden, and A.~Winter, ``Infinitely many constrained inequalities for the von Neumann entropy,'' \emph{IEEE Trans. Inf. Theory} \textbf{58}, 3657--3663 (2012).
\href{https://doi.org/10.1109/TIT.2012.2185036}{doi:10.1109/TIT.2012.2185036}.
Preprint: \href{https://arxiv.org/abs/1107.0624}{arXiv:1107.0624} (2011).

\bibitem{Pippenger2003}
N.~Pippenger, ``The inequalities of quantum information theory,'' \emph{IEEE Trans. Inf. Theory} \textbf{49}, 773--789 (2003).
\href{https://doi.org/10.1109/TIT.2003.809569}{doi:10.1109/TIT.2003.809569}.

\bibitem{Huang2025}
S.-L.~Huang, T.~Rippchen, and M.~Berta,
``Quantum Entropy Prover,''
in \emph{2025 IEEE International Symposium on Information Theory (ISIT)},
Ann Arbor, MI, USA, 2025, pp.~1--6.
\href{https://doi.org/10.1109/ISIT63088.2025.11195418}{doi:10.1109/ISIT63088.2025.11195418}.
\href{https://arxiv.org/abs/2501.16025}{arXiv:2501.16025}.

\bibitem{LindenWinter2005}
N.~Linden and A.~Winter, ``A new inequality for the von Neumann entropy,'' \emph{Commun. Math. Phys.} \textbf{259}, 129--138 (2005).
\href{https://doi.org/10.1007/s00220-005-1361-2}{doi:10.1007/s00220-005-1361-2}.

\bibitem{Christandl2023}
M.~Christandl, B.~Durhuus, and L.~H.~Wolff, ``Tip of the quantum entropy cone,'' \emph{Phys. Rev. Lett.} \textbf{131}, 240201 (2023).
\href{https://doi.org/10.1103/PhysRevLett.131.240201}{doi:10.1103/PhysRevLett.131.240201}.

\bibitem{WinterOIST2024}
A.~Winter, ``The quest for the laws of (quantum) information theory,'' talk at \emph{Quantum Extreme Universe: Matter, Information, and Gravity}, Okinawa Institute of Science and Technology, 23 October 2024.
\href{https://vimeo.com/1022735958/ccf75395e8#t=48m39s}{Recorded discussion of the Weyl construction, 48:39--49:40}.

\bibitem{VollbrechtWolf2002}
K.~G.~H.~Vollbrecht and M.~M.~Wolf, ``Conditional entropies and their relation to entanglement criteria,'' \emph{J. Math. Phys.} \textbf{43}, 4299--4306 (2002).
\href{https://doi.org/10.1063/1.1498490}{doi:10.1063/1.1498490}.

\bibitem{NielsenKempe2001}
M.~A.~Nielsen and J.~Kempe, ``Separable states are more disordered globally than locally,'' \emph{Phys. Rev. Lett.} \textbf{86}, 5184--5187 (2001).
\href{https://doi.org/10.1103/PhysRevLett.86.5184}{doi:10.1103/PhysRevLett.86.5184}.

\bibitem{GrossWalter2013}
D.~Gross and M.~Walter, ``Stabilizer information inequalities from phase space distributions,'' \emph{J. Math. Phys.} \textbf{54}, 082201 (2013).
\href{https://doi.org/10.1063/1.4818950}{doi:10.1063/1.4818950}.

\bibitem{Rubboli2026}
R.~Rubboli, B.~Regula, M.~Berta, L.~Lami, and M.~Tomamichel, ``Entropic measures of quantum information'' (2026).
\href{https://arxiv.org/abs/2611.08254}{arXiv:2611.08254}.

\bibitem{Chan2003}
T.~H.~Chan, ``Balanced information inequalities,'' \emph{IEEE Trans. Inf. Theory} \textbf{49}, 3261--3267 (2003).
\href{https://doi.org/10.1109/TIT.2003.820037}{doi:10.1109/TIT.2003.820037}.

\bibitem{HacklBianchi2021}
L.~Hackl and E.~Bianchi, ``Bosonic and fermionic Gaussian states from K\"ahler structures,'' \emph{SciPost Phys. Core} \textbf{4}, 025 (2021).
\href{https://doi.org/10.21468/SciPostPhysCore.4.3.025}{doi:10.21468/SciPostPhysCore.4.3.025}.

\bibitem{MMRV2002}
K.~Makarychev, Y.~Makarychev, A.~Romashchenko, and N.~Vereshchagin, ``A new class of non-Shannon-type inequalities for entropies,'' \emph{Commun. Inf. Syst.} \textbf{2}, 147--166 (2002).
\href{https://doi.org/10.4310/CIS.2002.v2.n2.a3}{doi:10.4310/CIS.2002.v2.n2.a3}.

\bibitem{Kaced2018}
T.~Kaced, ``Information inequalities are not closed under polymatroid duality,'' \emph{IEEE Trans. Inf. Theory} \textbf{64}, 4379--4381 (2018).
\href{https://doi.org/10.1109/TIT.2018.2823328}{doi:10.1109/TIT.2018.2823328}.
Preprint: \href{https://arxiv.org/abs/1611.04109}{arXiv:1611.04109} (2016).

\bibitem{WuLiuKang2023}
J.~Wu, N.~Liu, and W.~Kang, ``The closure of the entropy region is not closed under polymatroid duality for four discrete random variables,'' \emph{ISNCC} (2023), pp.~1--4.
\href{https://doi.org/10.1109/ISNCC58260.2023.10323996}{doi:10.1109/ISNCC58260.2023.10323996}.

\bibitem{RenesBoileau2008}
J.~M.~Renes and J.-C.~Boileau, ``Physical underpinnings of privacy,'' \emph{Phys. Rev. A} \textbf{78}, 032335 (2008).
\href{https://doi.org/10.1103/PhysRevA.78.032335}{doi:10.1103/PhysRevA.78.032335}.

\bibitem{BeigiGohari2014}
S.~Beigi and A.~Gohari, ``On dimension bounds for auxiliary quantum systems,'' \emph{IEEE Trans. Inf. Theory} \textbf{60}, 368--387 (2014).
\href{https://doi.org/10.1109/TIT.2013.2286079}{doi:10.1109/TIT.2013.2286079}.

\bibitem{Sun2026}
H.~Sun, ``Which classical entropy inequalities hold for quantum states? A five-party counterexample and the pure Gaussian cone,'' \href{https://arxiv.org/abs/2612.03820v1}{arXiv:2612.03820} (2026).

\end{thebibliography}
\end{document}